\documentclass[a4paper, 10pt, twocolumn]{article} 
\usepackage[british]{babel}
\usepackage{microtype}
\usepackage{amsmath,amsfonts,amsthm}
\usepackage[svgnames,table]{xcolor}
\definecolor{GammaDarkGreen}{rgb}{0.113,0.278,0.2745}
\definecolor{GammaCharcoal}{rgb}{0.0706, 0.0706, 0.0706}
\definecolor{GammaRed}{HTML}{B71325}
\definecolor{GammaGreen}{HTML}{004846}
\usepackage{booktabs}
\usepackage{lastpage}
\usepackage{graphicx}
\usepackage{enumitem}
\setlist{leftmargin=*,itemsep=0.4ex,parsep=0ex,topsep=0.8ex,partopsep=0ex}
\setlist[itemize]{label=\color{GammaRed}$\triangleright$}
\usepackage{sectsty}
\chapterfont{\normalfont\Large\color{GammaRed}}
\sectionfont{\normalfont\Large\color{GammaRed}}
\subsectionfont{\normalfont\large\color{GammaCharcoal}}
\subsubsectionfont{\normalfont\normalsize\color{GammaGreen}}

\usepackage{subfig}

\usepackage{caption}
\DeclareCaptionLabelFormat{abbrevfig}{\color{GammaRed}Fig.\ #2}
\DeclareCaptionLabelFormat{abbrevtab}{\color{GammaRed}Tab.\ #2}
\usepackage[pdftex]{hyperref}
\pdftrailerid{}
\hypersetup{colorlinks=true,linkcolor=GammaDarkGreen,citecolor=GammaDarkGreen,filecolor=GammaDarkGreen,urlcolor=GammaDarkGreen}

\addto\extrasenglish{%
}

\usepackage{geometry}
\usepackage[utf8]{inputenc}
\usepackage[T1]{fontenc}
\IfFileExists{nimbusmononarrow.sty}{\usepackage{nimbusmononarrow}}{}
\usepackage{tgheros}
\usepackage{sansmath}
\usepackage{fancyhdr}
\usepackage{titling}

\newcommand{\authorstyle}[1]{{\large\color{GammaCharcoal}#1}}
\newcommand{\institution}[1]{{\footnotesize\itshape\color{GammaDarkGreen}#1\/}}
\newcommand{\onbehalf}[1]{{\large\color{GammaCharcoal}#1}}

\pretitle{%
    \noindent
    \begin{minipage}[t]{0.63\textwidth}\vspace{20pt}
        \LARGE\color{GammaRed}
}

\posttitle{%
    \end{minipage}%
    \hfill
    \begin{minipage}[t]{0.33\textwidth}\vspace{-50pt}
        \raggedleft
        \includegraphics[width=\linewidth]{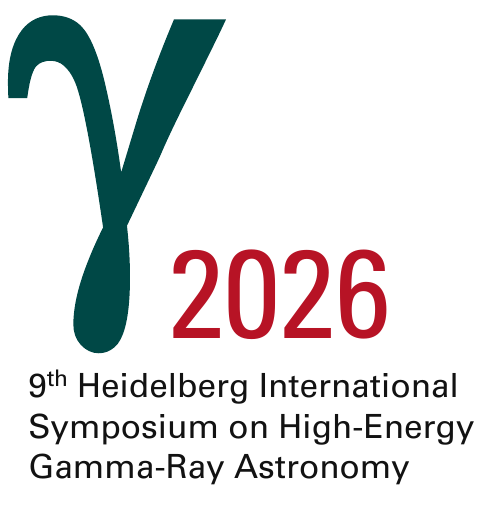}
    \end{minipage}%
}

\preauthor{\color{GammaDarkGreen}}
\postauthor{}
\predate{\begin{flushleft}\large\color{GammaRed}}
\postdate{\par\end{flushleft}}

\usepackage{lettrine}
\usepackage{xstring}
\newcommand{\initial}[1]{\lettrine[lines=2,findent=4pt,nindent=0pt]{\color{GammaRed}\emph{#1}}{}}
\newcommand{\lettrineabstract}[1]{\StrLeft{#1}{1}[\firstletter]\initial{\firstletter}\emph{{\StrGobbleLeft{#1}{1}}}}

\usepackage[backend=bibtex,style=numeric-comp,sorting=none,giveninits=true,citestyle=numeric]{biblatex}
\usepackage[autostyle=true]{csquotes}

\usepackage{lipsum}  

\usepackage[percent]{overpic}
\usepackage{xspace}
\usepackage{tikz}
\usepackage{xcolor}
\usepackage{amsfonts,amsmath}
\usepackage{float,multirow}

\def\elivn{\ensuremath{E_{\text{LIV},n}}\xspace}
\def\elivun{\ensuremath{E_{\text{LIV},n=1}}\xspace}
\def\elivde{\ensuremath{E_{\text{LIV},n=2}}\xspace}
\def\eliv{\ensuremath{E_{\text{LIV}}}\xspace}
\def\kjp{\ensuremath{\kappa^\text{JP}(z)}\xspace}%

\title{
    Lorentz invariance violation search with flaring active galactic nuclei observations of the first Large-Sized Telescope of CTAO 
}

\author{
	\authorstyle{C.~Plard\textcolor{GammaDarkGreen}{\textsuperscript{1}} and S.~Caroff\textcolor{GammaDarkGreen}{\textsuperscript{2}}  \onbehalf{for the CTAO-LST Collaboration}}
	\newline\newline
    {\footnotesize
        \textsuperscript{\color{GammaDarkGreen}1}\institution{CNRS, LPNHE, Paris, 75005, France.}
        \textsuperscript{\color{GammaDarkGreen}2}\institution{CNRS, LAPP, Annecy, 74940, France.}
    }\\
}

\date{\today}
\newcommand{\website}{\href{https://plan.events.mpg.de/event/543/}{Proceedings of the 9th Heidelberg Gamma-Ray Symposium}} 

\begin{document}
\sansmath\maketitle
\thispagestyle{fancy}

\lettrineabstract{Rapid variability in very-high-energy (VHE) astrophysical sources—such as pulsars, gamma-ray bursts (GRBs), and flaring active galactic nuclei (AGN)—provides a way to probe potential violations of Lorentz invariance (LIV). These effects can be explored through measurements of time delays in the arrival of VHE photons. However, a significant source of uncertainty arises from delays unrelated to LIV that may be introduced by some intrinsic emission processes within the sources. To mitigate this limitation, we aim to combine observations from multiple sources, located at different redshifts. In this work, we present the results of a uniform analysis applied to all AGN observations obtained with the first Large-Sized Telescope of the forthcoming Cherenkov Telescope Array Observatory (CTAO). Our study includes a systematic search for intra-night variability in archival datasets corresponding to nights with significant excess detections among selected targets. By combining these observations, we place constraints on the characteristic energy scales at which deterministic or stochastic LIV effects may occur.}

\section{Lorentz invariance violation search using delays in gamma-rays arrival times}

Several approaches to quantum gravity predict that spacetime may possess a discrete or quantized structure. One possible consequence of this hypothesis is an energy-dependent propagation velocity for massless particles, such as photons, which would imply a violation of Lorentz invariance (LIV). Such a phenomenon can be described through a modified dispersion relation~\cite{amelino_deter}:
\begin{equation}\label{eq:disp}
E^2 = p^2 c^2 \left[1 \pm \sum_{n=1}^\infty \bigg (\frac{E}{\elivn}\bigg )^n \right],
\end{equation}
where $E$ and $p$ represent the photon energy and momentum, respectively, $c$ is the speed of light in vacuum, and $\elivn$ denotes the characteristic energy scale at which LIV effects become relevant. The two possible signs describe subluminal and superluminal photon propagation. An observable consequence of this modification would be an energy-dependent difference in the arrival times of photons originating from the same astrophysical source. When this effect follows a universal dependence on photon energy, it is commonly classified as \emph{deterministic} LIV~\cite{amelino_deter}, which constitutes the most extensively investigated scenario. For two photons, labelled $i$ and $j$, with respective energies $E_i$ and $E_j$, the predicted difference in their arrival times at Earth can be expressed as~\cite{j_p}:
\begin{equation}\label{eq:delay}
\Delta t_n \simeq \pm \frac{n+1}{2}\frac{\Delta E^n}{H_0 \elivn^n} \kappa(z),
\end{equation}
where $\Delta E^n = E_i^n - E_j^n$, $H_0$ denotes the Hubble constant, and $\kappa(z)$ is a redshift-dependent function describing the effects of cosmological expansion during photon propagation.

A different phenomenological scenario, known as \emph{stochastic} LIV, has also been proposed~\cite{amelino_stoch}. Unlike the deterministic case, it predicts a statistical dispersion in photon arrival times rather than a systematic energy-dependent shift. More specifically, the arrival-time distribution of photons at Earth is assumed to follow a Gaussian distribution centred on $T_c$, corresponding to the arrival time of low-energy photons. For these photons, quantum-gravity corrections are assumed to be negligible, such that their propagation velocity remains equal to $c$. The width of this distribution, characterized by its standard deviation $\sigma_t$, is described by the same expression as the deterministic time delay in Equation~\ref{eq:delay}. However, this scenario allows only positive values of $\sigma_t$ to be investigated.

Since no LIV signature has been established experimentally, the objective is to place constraints on the characteristic energy scale $\elivn$, which is generally expected to be comparable to the Planck energy, $E_P \sim 10^{19}$~GeV. These constraints are investigated at first ($n=1$) and second ($n=2$) order in the modified dispersion relation. The most promising astrophysical targets are sources capable of producing sufficiently intense photon emission over a wide energy range, together with rapid temporal variations. In this respect, pulsars, gamma-ray bursts (GRBs), and flaring active galactic nuclei (AGN) are therefore particularly suitable candidates.

LIV searches are subject to two important sources of uncertainty. The first concerns the parametrization of the cosmological propagation term $\kappa(z)$, whose functional form can have a substantial influence on the resulting sensitivity to LIV~\cite{kappa}. In the present study, we use the formulation introduced by Jacob and Piran~\cite{j_p}, referred to as \kjp, which exhibits an increasing dependence on redshift. Analysing astrophysical sources distributed over a broad redshift interval provides an additional means of testing the robustness of the results against the adopted parametrization.

The second difficulty arises from potential intrinsic time delays associated with the emission mechanisms of the sources themselves. Such delays may originate from physical processes occurring within the emitting region and can differ from one source to another, or even between individual flaring episodes of the same AGN. Unlike propagation-induced LIV delays, these intrinsic contributions are not expected to exhibit a universal redshift dependence. Conversely, a genuine LIV signature should produce a consistent effect across different sources and flares, with an induced time delay evolving according to the cosmological factor $\kappa(z)$. Therefore, the simultaneous study of multiple astrophysical objects, or distinct flaring episodes occurring at different redshifts, offers a way to disentangle intrinsic emission effects from possible LIV-induced propagation delays.

Motivated by these considerations, a dedicated working group was established~\cite{icrc_glivwg}~\cite{first_combined_study}, bringing together four major imaging atmospheric Cherenkov telescope experiments: H.E.S.S., MAGIC, VERITAS, and LST-1, the first Large-Sized Telescope of the Cherenkov Telescope Array Observatory (CTAO). The objective is to combine their observational results within a common framework to improve the constraints on LIV. The present work describes the contribution of LST-1 to this collaborative effort, using a homogeneous analysis of all suitable AGN observations available to the experiment. For this purpose, we developed \texttt{gammaLIV}~\cite{gammaliv}, a dedicated analysis pipeline built upon \texttt{gammapy}~\cite{gammapy2023}, the official high-level data analysis framework adopted by CTAO.

\section{Search for time variability within LST-1 observations of flaring AGN}

The dataset analysed in this work comprises all AGN observed with LST-1 between January 2021 and May 2025 for which redshift measurements are available. Following the application of standard data quality selection criteria, the final sample consists of 32 sources, corresponding to a total observation time of 507 hours collected over 502 distinct nights.

\subsection{Optimization of the data cuts using LST-1 observations of Crab Nebula}

Identifying rapid variability within individual observing nights requires maximizing the significance~\cite{li_ma} of source detections. This is achieved by improving the signal-to-background ratio through the application of event selection criteria, generally referred to as \emph{cuts}. Among these criteria, the \emph{gammaness} parameter plays an important role. It is a score ranging from 0 to 1, assigned to each reconstructed event, indicating how likely the primary particle would be a gamma ray rather than background event (cosmic-ray particles, in particular protons). Events are retained in the final analysis only if their gammaness exceeds a specified threshold. Since the optimal threshold may depend on the characteristics of the source, we developed a dedicated optimization procedure~\cite{icrc_lst}. This method relies on adjusting the gamma-ray signal from the Crab Nebula to reproduce the expected flux of a given source, by adapting four parameters: the source redshift, spectrum index, observing time and integrated intrinsic spectrum (in Crab unit).  The optimized gammaness cut for a given source is the cut yielding the highest significance derived from the corrected excess corresponding to the cut dataset. This method was applied on the 155 hours of Crab observations from January 2021 to May 2025 selected through the LST-1 standard data quality criteria. We established a catalogue of optimized cuts for all AGN observed with LST-1, which has also been made available to the LST collaboration for use in other analyses.

\subsection{Searching for fast-variability within LST-1 observations of AGN}

For AGN, the rapid temporal variations relevant to LIV investigations are expected to occur on timescales comparable to the duration of a single observing night. We therefore first identify nights with a statistically significant source detection, requiring a total detection significance above $5\sigma$. This selection yields 161 \emph{significant} observing nights, covering 9 different sources. For each selected night, the integrated gamma-ray flux was reconstructed as a function of time to produce a corresponding \emph{light curve} (LC).

\begin{figure}
\begin{center}
\begin{overpic}[scale=0.6]{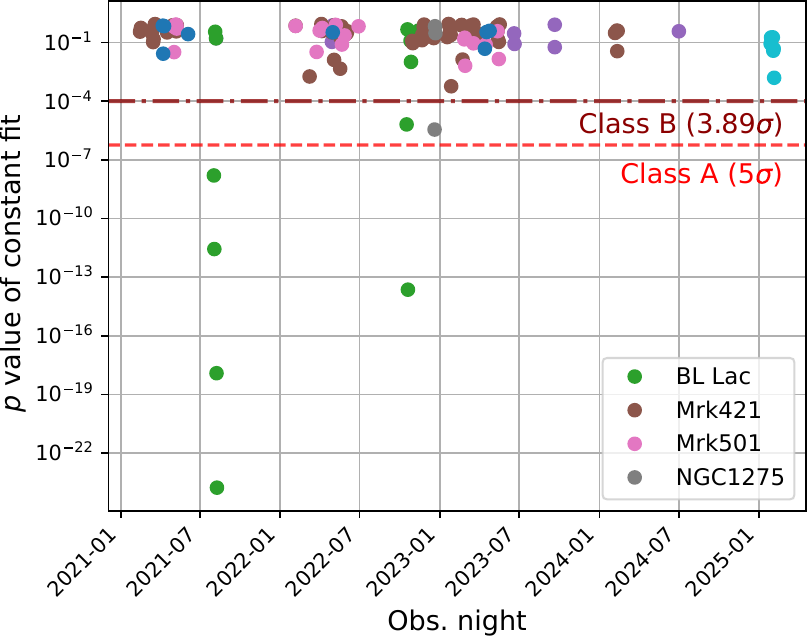}
            \put(60,38){\makebox(0,0){\textcolor{red!30}{\LARGE PRELIMINARY}}}
\end{overpic}
\end{center}
\caption[]{P-value obtained from fitting a constant function to the light curve of each observing night with a detection significance greater than $5\sigma$, for each AGN.}
\label{fig:pvalues}
\end{figure}

To identify intra-night variability, each LC is fitted with a constant-flux model. An observing night is classified as \textit{variable} if the constant-flux hypothesis can be rejected with a significance greater than a given threshold. In our analysis, this threshold defines two levels of variability. The first one, class A (high), corresponds to the usual level of $5\sigma$ ($5\times10^{-7}$). To determine the second one, class B (medium), we use Crab Nebula data. As its flux is considered constant at high energy, we selected the exclusion value such that not any p-value is excluded. This yields a threshold value of $1\times10^{-4}$, corresponding to a level of $\sim 3.89\sigma$. Figure \ref{fig:pvalues} shows the p-value of the constant fit applied on all LC of our dataset with the two criterion that we have defined. Based on this, we produced a catalog of two types of variability for all LST-1 AGN observations, summarized in Table \ref{tab:var}, that is available to the LST community. Two AGN are showing intra-night variability: BL Lacertae and NGC 1275, with a redshift of 0.069 and 0.018, respectively. In the rest of this study, we only exploited the five class A \emph{variable} nights.
\begin{table}
    \centering
    \footnotesize
    \renewcommand{\arraystretch}{1.3}
    \begin{tabular}{|l|l|}
        \hline
        \rowcolor{lightgray}
        Class A - $5\sigma$ & Class B - $3.89\sigma$ \\
        \hline \hline
        \textbf{BL Lacertae} & \textbf{BL Lacertae} \\
        2021-08-02 & 2022-10-17\\
        2021-08-03 & \textbf{NGC 1275}\\
        2021-08-08 & 2022-11-20 \\
        2021-08-09 & \\
        2022-10-20 & \textcolor{red!50!black}{PRELIMINARY}\\
        \hline
\end{tabular}
    \caption{Observing nights showing intra-night variability within LST-1 data of AGN.}
    \label{tab:var}
\end{table}

\subsection{Characterization of the time and energy distributions}

The LIV analysis of these five variable nights requires an adequate description of both the photon energy spectrum and the temporal emission profile. The latter is characterized using low-energy events, defined here as those with reconstructed energies below the median energy of the corresponding sample. Regarding the spectral modeling, we investigated whether a log-parabola parametrization provides a statistically significant improvement over a simple power-law description. An improvement was considered significant only if it exceeded the $5\sigma$ level. The results indicate that a power-law model provides the preferred description for all five observing nights.

\begin{figure}
    \centering
    \includegraphics[width=7.5cm]{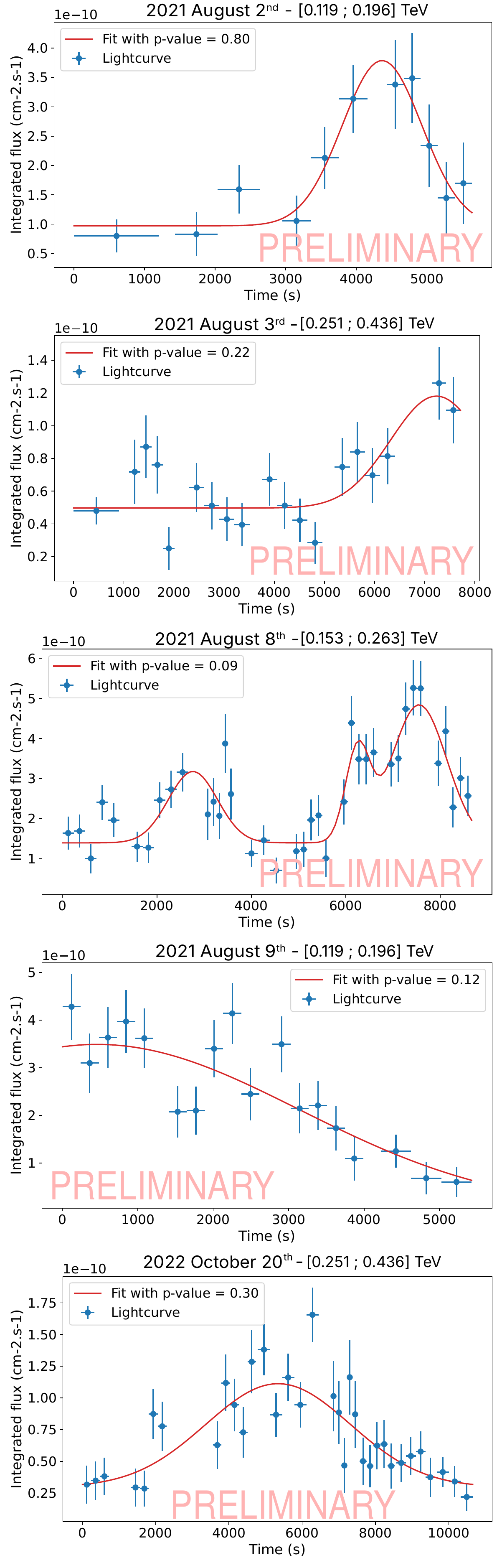}
    \caption{Light curves of BL Lac variable nights of class A at energies $E$ below the median energy. On each LC, the red curve represents the simplest model which fit p-value is not excluded at 2$\sigma$.}
    \label{fig:lc}
\end{figure}

The temporal profile of each LC was subsequently modeled using a hierarchy of increasingly complex functions. Starting with the simplest parametrization, ranging from an affine function to a combination of $n$ Gaussian components and a constant term, additional complexity was introduced only when required to obtain an acceptable goodness of fit. The adopted model was therefore the simplest one for which the corresponding p-value exceeded 0.05, indicating that the hypothesis could not be rejected at the $2\sigma$ level. With this procedure, a single Gaussian component ($n=1$) was sufficient to describe the temporal profiles of four out of the five variable nights of class A. The remaining night, August 8th, 2021, required a more complex parametrization consisting of three Gaussian components ($n=3$). The LC and their fitted models are shown Figure \ref{fig:lc}.

\section{Constraints on deterministic and stochastic LIV effects and discussion}

\subsection{Search for LIV using the maximum-likelihood technique}

The search for energy-dependent photon arrival-time delays is carried out using a maximum-likelihood (ML) approach~\cite{ml_method}, implemented in the \texttt{LIVelihood} software package~\cite{first_combined_study}, specifically developed for LIV investigations with Cherenkov telescopes. The likelihood function $\mathcal{L}(\lambda)$ is maximized with respect to the \emph{lateshift} parameter $\lambda_n$, whose units are s TeV$^{-n}$. This parameter is defined as:
\begin{equation}
    \lambda_n = \frac{\Delta t_n\text{ or }\sigma_t}{\Delta E^n\kappa_n(z)}= \pm \frac{n+1}{2H_0}\frac{1}{\elivn^n}.
\end{equation}

For each individual source $s$, corresponding either to an observing night (flare) or to a source considered as a whole, a likelihood function $\mathcal{L}_s(\lambda)$ is constructed by combining the probability density functions associated with the detection of all individual events $i$, characterized by their reconstructed energies $E_i$ and arrival times $t_i$. When several sources or observing nights are analysed simultaneously, their contributions are combined through the sum of their individual log-likelihood functions, $\sum_s\log\mathcal{L}_s(\lambda)$.

The determination of the final constraints relies on a dedicated procedure~\cite{icrc_glivwg}~\cite{icrc_lst}, based on Monte Carlo simulations. These simulations serve both to calibrate the analysis method and to quantify potential biases and systematic uncertainties. Specifically, the global likelihood is evaluated for each of 1000 simulated datasets. This provides distributions of the reconstructed lateshift parameters and their associated uncertainties, from which the final measurements and corresponding 95\% confidence intervals are derived. The central values and uncertainties reported in the results correspond to the means of the respective distributions.

\subsection{Results and discussion}

\begin{figure}
\begin{center}
\begin{overpic}[scale=0.6]{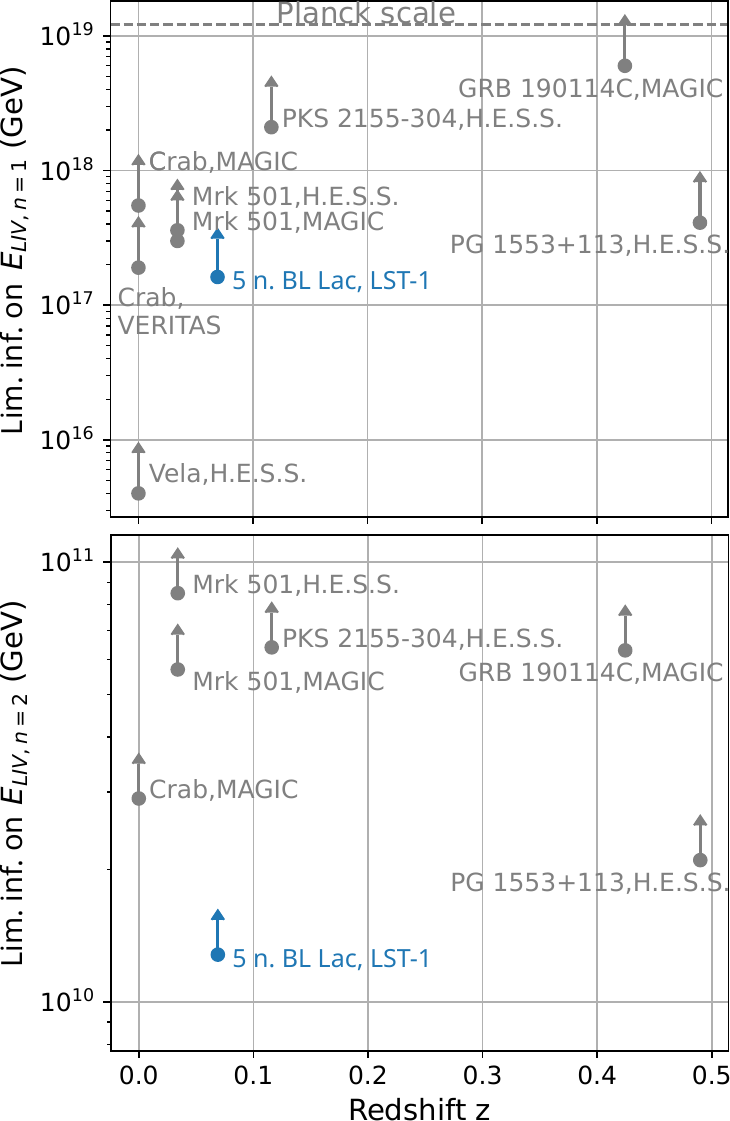}
            \put(35,10){\makebox(0,0){\textcolor{red!30}{\LARGE PRELIMINARY}}}
            \put(35,65){\makebox(0,0){\textcolor{red!30}{\LARGE PRELIMINARY}}}
\end{overpic}
\end{center}
\caption[]{Comparison of the constraints on subluminal deterministic LIV obtained with different Cherenkov telescope experiments~\cite{first_combined_study}, for the linear ($n=1$, top) and quadratic ($n=2$, bottom) corrections to the dispersion relation.}
\label{fig:lims}
\end{figure}

The results are presented in Table~\ref{tab:lims}. No statistically significant LIV signature is identified at either first or second order, allowing lower limits to be established on the characteristic energy scale $\elivn$. Figure~\ref{fig:lims} compares the resulting constraints on subluminal deterministic LIV with previously published limits obtained using other Cherenkov telescope observations. The strongest constraint reported so far comes from Fermi observations of GRB 090510~\cite{grb090510_fermi_liv_2013}, yielding $\eliv > 9.3 \times 10^{19}$~GeV. While the limits obtained in this work are approximately one to two orders of magnitude weaker, previous investigations~\cite{kappa}~\cite{icrc_glivwg} have demonstrated that LIV constraints can be strongly affected by the adopted parametrization of the cosmological propagation function $\kappa(z)$.

Concerning stochastic LIV, only one constraint has been reported in the literature. Based on Fermi observations of GRB 090510, this study established a lower limit of $\eliv > 3.2 \times 10^{19}$~GeV~\cite{amelino_stoch}. Following the recommendations of an earlier investigation~\cite{kappa}, we intend to extend our analysis pipeline to these observations. This will provide an independent validation of our methodology while enabling the inclusion of GRB 090510 in the combined analysis.

An important aspect of the present work is that it provides the first LIV constraint obtained by combining several AGN flaring episodes. This approach offers improved robustness against possible intrinsic time delays associated with individual sources or flares. Furthermore, the resulting dataset is intended to be incorporated into a broader multi-instrument analysis involving observations from the other Cherenkov telescope facilities. Such a combination is expected to strengthen the constraints and reduce their dependence on both source-related astrophysical effects and the adopted cosmological propagation model $\kappa(z)$.
\begin{table}
    \centering
    \footnotesize
    \renewcommand{\arraystretch}{1.3}
    \begin{tabular}{|p{0.65cm}|p{1.6cm}|p{1.7cm}|p{1.7cm}|}
        \hline
        \rowcolor{lightgray}
        \multicolumn{2}{|c|}{\raisebox{-0.5ex}{\textcolor{red!50!black}{\Large PRELIMINARY}}} &
        \textbf{Deterministic} &
        \textbf{Stochastic} \\
        \hline \hline

        \multirow{3}{*}{$n=1$}
        & $\lambda_1$ (s TeV$^{-1}$)
        & $-58^{+2757}_{-2952}$
        & $446^{+7799}_{-N/A}$ \\
        \cline{2-4}
        & Subluminal $\elivun >$
        & $2\times10^{17}$ GeV
        & $5\times10^{16}$ GeV \\
        \cline{2-4}
        & Superluminal $\elivun >$
        & $1\times10^{17}$ GeV
        & -- \\
        \hline

        \multirow{3}{*}{$n=2$}
        & $\lambda_2$ (s TeV$^{-2}$)
        & $-669^{+4645}_{-5495}$
        & $1517^{+13558}_{-N/A}$ \\
        \cline{2-4}
        & Subluminal $\elivde >$
        & $1\times10^{10}$ GeV
        & $6\times10^{9}$ GeV \\
        \cline{2-4}
        & Superluminal $\elivde >$
        & $1\times10^{10}$ GeV
        & -- \\
        \hline
\end{tabular}
    \caption{Measured lateshift parameters and corresponding lower limits on the characteristic energy scale of LIV effects.}
    \label{tab:lims}
\end{table}

\section{Conclusion}

We have carried out a systematic and homogeneous analysis of all AGN with measured redshifts observed by LST-1 up to May 2025, with the objective of identifying rapid flux variability within individual observing nights. We could establish a catalog of fast variability within AGN data of LST-1. This investigation revealed five observing nights of  BL Lacertae with significant intra-night variability. These flaring episodes were subsequently combined to investigate potential deterministic and stochastic LIV signatures. Since no statistically significant evidence of either effect was found, lower limits on the characteristic LIV energy scale $E_{\mathrm{LIV},n}$ were obtained for both the linear ($n=1$) and quadratic ($n=2$) terms of the modified dispersion relation.

This study provides the first constraints on LIV derived from the combined analysis of multiple AGN flares observed with a Cherenkov telescope. Future developments will focus on expanding the source sample and increasing the number of flaring episodes included in the combined analysis. An initial step will consist of incorporating additional variable nights identified in LST-1 observations showing lower variability. The same systematic analysis strategy will subsequently be extended to AGN observations from the other experiments participating in the working group, namely H.E.S.S., MAGIC, and VERITAS.

\section*{Acknowledgments}

The CTAO-LST collaboration gratefully acknowledges financial support from the agencies and organizations listed here: \par\noindent\href{https://lst.iac.es/collaboration/acknowledgments}{https://lst.iac.es/collaboration/acknowledgments}. and the funding from the French Programme d'investissements d'avenir through the Enigmass Labex.

\printbibliography[title={References}]

\clearpage
\onecolumn
\section*{Full Author List: CTAO-LST Collaboration}
\scriptsize
\noindent
\vskip1cm
\tiny{\noindent
K.~Abe$^{1}$,
S.~Abe$^{2}$,
A.~Abhishek$^{3}$,
F.~Acero$^{4,5}$,
A.~Aguasca-Cabot$^{6}$,
I.~Agudo$^{7}$,
I.~Albanese$^{8,9}$,
D.~Ambrosino$^{10}$,
F.~Ambrosino$^{11}$,
L.~A.~Antonelli$^{11}$
% ...
}\\

\tiny{\noindent$^{1}${Department of Physics, Tokai University, 4-1-1, Kita-Kaname, Hiratsuka, Kanagawa 259-1292, Japan}.
$^{2}${Division of Physics and Astronomy, Graduate School of Science, Kyoto University, Sakyo-ku, Kyoto, 606-8502, Japan}.
$^{3}${INFN and Università degli Studi di Siena, Dipartimento di Scienze Fisiche, della Terra e dell'Ambiente (DSFTA), Sezione di Fisica, Via Roma 56, 53100 Siena, Italy}.
$^{4}${Université Paris-Saclay, Université Paris Cité, CEA, CNRS, AIM, F-91191 Gif-sur-Yvette Cedex, France}.
$^{5}${FSLAC IRL 2009, CNRS/IAC, La Laguna, Tenerife, Spain}.
$^{6}${Institut de Fisica d'Altes Energies (IFAE), The Barcelona Institute of Science and Technology, Campus UAB, 08193 Bellaterra (Barcelona), Spain}.
$^{7}${Instituto de Astrofísica de Andalucía-CSIC, Glorieta de la Astronomía s/n, 18008, Granada, Spain}.
$^{8}${Centro di Ateneo di Studi e Attività Spaziali “Giuseppe Colombo”, Via Venezia 1, I-35131 Padova - Italy}.
$^{9}${INFN Sezione di Padova and Università degli Studi di Padova, Via Marzolo 8, 35131 Padova, Italy}.
$^{10}${INFN Sezione di Napoli, Via Cintia, ed. G, 80126 Napoli, Italy}.
$^{11}${INAF - Osservatorio Astronomico di Roma, Via di Frascati 33, 00040, Monteporzio Catone, Italy}.
% ...
}




\end{document}